\documentclass[intlimits,twoside,a4paper]{article}

\usepackage[utf8]{inputenc}

\usepackage{amsthm}
\usepackage[eqsecnum]{cmpj3}

\newtheorem{theorem}{Theorem}

\theoremstyle{definition}

\theoremstyle{remark}

\usepackage[eqsecnum]{cmpj3}

\issue{2026}{29}{4}{43502}
\doinumber{10.5488/CMP.29.43502}
\title[Kinetic evolution of an open system with initial correlations]%
{Kinetic evolution of an open system of hard spheres with initial correlations%
}

\author[I.V. Gapyak]{I. V. Gapyak\orcid{0000-0003-2102-1583}\thanks{Email: \email{ihor.v.hapiak@lpnu.ua}.}
}
\address{
 Lviv Polytechnic National University, 12 S. Bandery Str., 79013 Lviv, Ukraine
}


\date{Received 13 September 2026; revised 11 October 2026; accepted 14 October 2026; published 30~December~2026}

\begin{document}

\maketitle

\begin{abstract}
An approach to the kinetic description of the evolution of a tracer hard sphere in an environment consisting of an arbitrary but finite number of hard spheres, taking into account the initial correlations in such a system, is justified. On the basis of the constructed kinetic cluster expansions, a generalized Fokker--Planck kinetic equation with initial correlations is derived and a sequence of explicitly defined functionals of the solution to this equation is constructed.
%
%
\printkeywords
%
\end{abstract}

\section{Introduction}

One of the central problems in non-equilibrium statistical mechanics is the rigorous mathematical derivation of kinetic equations describing the irreversible macroscopic behavior of many-particle systems from underlying reversible microscopic dynamics \cite{CGP97, Sp91}. In the classical kinetic theory, pioneered by Boltzmann and Enskog \cite{B72, E22}, the derivation of kinetic equations fundamentally relies on the assumption of a chaos condition (the absence of initial correlations), meaning that the initial state of the system is assumed to be factorized into a product of one-particle distribution functions.
However, the assumption of initially uncorrelated states is often too restrictive for realistic many-particle systems. Initial correlations naturally arise as a result of interactions and the preparation history of the system and may significantly affect its subsequent nonequilibrium evolution. They are particularly relevant in condensed-matter systems, where strong interparticle interactions give rise to nontrivial correlation structures, as well as in open classical and quantum systems and in
 quantum information processing \cite{Resi1977,Han2013, GG15, BrP2002, GV2015, PazSilva2019}.

As is well known, the Fokker--Planck kinetic equation describes the dynamics of open systems and was first formulated from phenomenological considerations in \cite{Fokker1914, Planck1917}. The consistent microscopic derivation of the Fokker--Planck equation on the basis of perturbation theory springs from the pioneering works of M. M. Bogolyubov \cite{BogolyubovKrylov1939,Bogolyubov1945, Bog1978}, where the nature of stochasticity in deterministic systems was elucidated for the first time. In modern research, the main approach to the rigorous justification of the Fokker--Planck kinetic equation lies in constructing the scaling (diffusion) limit \cite{Sp91} of a solution to evolution equations describing a system composed of a tracer particle and an environment, in particular, a solution of the corresponding BBGKY hierarchy. Rigorous results on the derivation of a non-Markovian generalized Fokker--Planck kinetic equation for an open system of hard spheres were obtained in \cite{GGmb, GG15}. Furthermore, the structural and functional properties of the Fokker--Planck kinetic equation, such as hypocoercivity and global hypoelliptic regularity, have recently been established \cite{Vill2026}. For an open quantum system with initial correlations, a quantum Fokker--Planck-type kinetic equation was established in \cite{GV2015, gap2023US}.

We also note that the Boltzmann equation with initial correlations was derived in \cite{G14}. Moreover, in~\cite{GG22}, the evolution of a system consisting of a finite or infinite number of hard spheres was described in terms of correlation functions.

In this paper, a rigorous approach to the kinetic description of an open system of hard spheres is developed, namely, a many-particle system consisting of a tracer hard sphere and an environment containing a non-fixed number of hard spheres. This approach is formulated for initial data specified by the one-particle reduced distribution function of the tracer hard sphere and the reduced distribution functions of the environment, together with the initial correlation functions. In particular, the initial data are represented in the form:
\begin{eqnarray*}
   &&F_{1+n}^0 = F_{1+0}^0 F_{0+n}^0g_{1+n},\,\,\, n \geqslant 1,
\end{eqnarray*}
where $F_{1+0}^0$ is the initial reduced distribution function of the tracer hard sphere, $F_{0+n}^0$ is the reduced distribution function of the environment, and $g_{1+n}$ is the initial correlation function between the tracer hard sphere and the environment. Based on the formulated kinetic cluster expansions of cumulants of groups of evolution operators, we prove that all possible states of an open system of hard spheres, determined by the non-perturbative solution of the Cauchy problem for the BBGKY hierarchy, can be described in terms of the reduced distribution function of a tracer hard sphere, determined by the generalized Fokker--Planck kinetic equation, and explicitly defined functionals of this function, without any approximations. It should be emphasized that the initial correlations explicitly enter each term of the series representing such a functional and are propagated through the action of the corresponding evolution operators.  We remark that specific Markovian Fokker--Planck-type kinetic equations can be derived from the constructed generalized non-Markovian Fokker--Planck kinetic equation in appropriate scaling limits or as a result of certain approximations.

The structure of this paper is as follows. In section~\ref{sec2}, we formulate the Cauchy problem for the BBGKY hierarchy of an open system of hard spheres with initial correlations and determine its non-perturbative solution. In section~\ref{sec3}, kinetic cluster expansions for such a system are introduced. In sections~\ref{sec4}--\ref{sec5}, the main result is formulated, namely, the obtained reduced functionals of state and the generalized Fokker--Planck equation with initial correlations is derived. In section~\ref{sec6}, conclusions on the obtained results are presented.

\section{The evolution of an open system of hard spheres with initial correlations}\label{sec2}

We consider an open system of hard spheres consisting of a tracer hard sphere and an environment containing an arbitrary but finite number of hard spheres in $\mathbb{R}^{3}$. 
Let all particles of such a system have a diameter $\sigma>0$. The tracer hard sphere with the mass $M$ is characterized by the phase coordinates
$(q,p)\equiv x\in\mathbb{R}^{3}\times\mathbb{R}^{3}$, and the identical hard spheres of the environment
with the mass $m$ are characterized by the phase coordinates
$(q_{i},p_{i})\equiv x_{i}\in\mathbb{R}^{3}\times\mathbb{R}^{3},\, i\geqslant 1$.
For the configurations of such an open system, the set
$\mathbb{W}_{1+n}\equiv\big\{(q,q_1,\ldots,q_n)\in\mathbb{R}^{3(1+n)}\big||q_i-q_j|<\sigma$
for at least one pair of indices  $(i,j):\,i\neq j\in\{1,\ldots,n\}$ or $|q-q_j|<\sigma$,
if $j\in\{1,\ldots,n\}\big\}$ is the set of forbidden configurations.

The evolution of an open system of hard spheres can be described either in terms of states or in terms of observables \cite{GGmb,GG15}.
In this paper, the evolution of such an open system of hard spheres is described by a sequence of reduced distribution functions $F(t)=(1,F_{1+0}(t,x),F_{1+1}(t,x,x_1),\ldots,F_{1+s}(t,$ $x,x_1,\ldots,x_s),\ldots)$ that satisfy the Cauchy problem for the BBGKY hierarchy \cite{CGP97,GGmb}. We assume that the initial state of the Cauchy problem for the BBGKY hierarchy contains correlations between the tracer hard sphere and the environment. 
\allowdisplaybreaks
\begin{eqnarray}\label{NelBog1}
   &&\frac{\partial}{\partial t}F_{1+0}(t)=\mathcal{L}_{1+0}^*F_{1+0}(t)+
     \int_{\mathbb{R}^{3}\times\mathbb{R}^{3}}\rd x_{1}
     \mathcal{L}_{\mathrm{int}}^*(\mathfrak{t},1)F_{1+1}(t),\nonumber\\
   &&\frac{\partial}{\partial t}F_{1+s}(t)=\mathcal{L}_{1+s}^*F_{1+s}(t)+
     \int_{\mathbb{R}^{3}\times\mathbb{R}^{3}}\rd x_{s+1}
     \mathcal{L}_{\mathrm{int}}^*(\mathfrak{t},s+1)F_{1+s+1}(t)\nonumber\\
   &&{}+\sum_{i=1}^{s}\int_{\mathbb{R}^{3}\times\mathbb{R}^{3}}\rd x_{s+1}
     \mathcal{L}_{\mathrm{int}}^*(i,s+1)F_{1+s+1}(t),\quad s\geqslant1,\\ \nonumber\\
\label{eq:NelBog2}
   && F_{1+s}(t)_{\mid t=0}=F_{1+0}^0(x)F^0_{0+s}(x_1,\ldots,x_s)g_{1+s}(x,x_1,\ldots,x_s),\quad s\geqslant0,
\end{eqnarray}
where $F_{1+s}(t)\doteq F_{1+s}(t,x,x_1,\ldots,x_s), \,\,\, s \geqslant 0,$ and the functions $g_{1+s}(x,x_1,\ldots,x_s), \,\,\, s \geqslant 1,$ define the initial correlations of hard spheres and equal to
zero on the set of forbidden configurations $\mathbb{W}_{1+s}$.

For $t\geqslant0$, in the hierarchy of evolution equations (\ref{NelBog1}), the operator $\mathcal{L}_{1+s}^*$
is defined by the following formula together with the corresponding boundary conditions on $\partial\mathbb{W}_{1+s}$ \cite{CGP97}:
\begin{eqnarray}\label{OperL}
   &&\mathcal{L}_{1+s}^*F_{1+s}(t)\doteq-
      \left\langle \frac{p}{M},\frac{\partial}{\partial q}\right\rangle_{\mid_{\partial\mathbb{W}_{1+s}}}
      F_{1+s}(t,x,x_1,\dots,x_s) \nonumber\\
   &&\hskip+21mm-\sum\limits_{i=1}^{s}
     \left\langle \frac{p_{i}}{m},\frac{\partial}{\partial q_{i}}\right\rangle_{\mid_{\partial
      \mathbb{W}_{1+s}}}F_{1+s}(t,x,x_1,\dots,x_s),\quad s\geqslant0,
\end{eqnarray}
where $\langle\cdot,\cdot\rangle$ denotes the scalar product. The operators $\mathcal{L}^{*}_{\mathrm{int}}(i,s+1)$
and $\mathcal{L}^{*}_{\mathrm{int}}(\mathfrak{t},s+1)$ are defined by the following expressions:
\begin{eqnarray}\label{aLint}
   &&\hskip-3mm\sum_{i=1}^{s}\int_{\mathbb{R}^{3}\times\mathbb{R}^{3}}\rd x_{s+1}
     \mathcal{L}_{\mathrm{int}}^*(i,s+1)F_{1+s+1}(t)\doteq\sigma^{2}
     \sum\limits_{i=1}^s\int_{\mathbb{R}^3\times\mathbb{S}_{+}^{2}}\rd p_{s+1}\rd\eta\,
     \left\langle\eta,\frac{p_i}{m}-\frac{p_{s+1}}{m}\right\rangle \nonumber\\ 
   &&{}\times\big(F_{1+s+1}(t,x,x_1,\ldots,q_i,p_i^{\star},\ldots,x_s,q_i-\sigma\eta,p_{s+1}^{\star})-
     F_{1+s+1}(t,x,x_1,\ldots,x_s,q_i+\sigma\eta,p_{s+1})\big), \nonumber\\
   &&\hskip-3mm\int_{\mathbb{R}^{3}\times\mathbb{R}^{3}}\rd x_{s+1}
     \mathcal{L}_{\mathrm{int}}^*(\mathfrak{t},s+1)F_{1+s+1}(t)\doteq\sigma^{2}
     \int_{\mathbb{R}^3\times\mathbb{S}_{0,+}^{2}}\rd p_{s+1}\rd\eta\,
     \left\langle\eta,\frac{p}{M}-\frac{p_{s+1}}{m}\right\rangle \nonumber \\
   &&{}\times \big(F_{1+s+1}(t,q,p^*,x_1,\ldots,x_s,q-\sigma\eta,p_{s+1}^{*})-
     F_{1+s+1}(t,x,x_1,\ldots,x_s,q+\sigma\eta,p_{s+1})\big) , 
\end{eqnarray}
where $\mathbb{S}_{+}^{2}\doteq\{\eta\in\mathbb{R}^{3}\big|\,|\eta|=1,\langle\eta,(p_i-p_{s+1})\rangle>0\}$
and $\mathbb{S}_{0,+}^{2}\doteq\{\eta\in\mathbb{R}^{3}\big|\,|\eta|=1,\langle\eta,(\frac{p}{M}-\frac{p_{s+1}}{m})\rangle>0\}$.
The momenta $p_{i}^{\star}$, $p_{s+1}^{\star}$ and $p^{*}$, $p_{s+1}^{*}$ are defined by equalities:
\begin{eqnarray}\label{eq:momenta}
   &&p_i^{\star}\doteq p_i-\eta\,\left\langle\eta,\left(p_i-p_{s+1}\right)\right\rangle, \nonumber\\
   &&p_{s+1}^{\star}\doteq p_{s+1}+\eta\,\left\langle\eta,\left(p_i-p_{s+1}\right)\right\rangle;\nonumber \\
   &&p^{*}\doteq p-\frac{2Mm}{M+m}\eta\,\left\langle\eta,\left(\frac{p}{M}-\frac{p_{s+1}}{m}\right)\right\rangle, \nonumber \\
   &&p_{s+1}^{*}\doteq p_{s+1}+\frac{2Mm}{M+m}\eta\,\left\langle\eta,\left(\frac{p}{M}-\frac{p_{s+1}}{m}\right)\right\rangle. 
\end{eqnarray}
For $t\leqslant0$, the BBGKY hierarchy generator is defined by the corresponding operator \cite{CGP97}.

To construct a solution of the Cauchy problem for the BBGKY hierarchy (\ref{NelBog1})--(\ref{eq:NelBog2}), we introduce the corresponding functional spaces.
Let $L^1_{1+n}\equiv L^1(\mathbb R^{3(1+n)}\times(\mathbb R^{3(1+n)}\setminus \mathbb{W}_{1+n}))$
be the space of integrable functions $f_{1+n}$ defined on the phase space of $1+n$ particles
that are symmetric with respect to the permutations of arguments $x_1,\ldots,x_n$, nonsymmetric
with respect to the permutations of the argument $x$ and arguments $x_1,\ldots,x_n$, and equal to
zero on the set of forbidden configurations $\mathbb{W}_{1+n}$.  We denote by $L_{1+n,0}^1\subset L^1_{1+n}$
the subspace of continuously differentiable functions with compact supports. Let $L^\infty_{1+n}\equiv L^\infty(\mathbb R^{3(1+n)}\times(\mathbb R^{3(1+n)}\setminus \mathbb{W}_{1+n}))$ be the space of bounded functions defined on the phase space of $1+n$ particles
that are symmetric with respect to the permutations of arguments $x_1,\ldots,x_n$, nonsymmetric
with respect to the permutations of the argument $x$ and arguments $x_1,\ldots,x_n$, and equal to
zero on the set of forbidden configurations $\mathbb{W}_{1+n}$.

If $F_{1+0}^0\in L^{1}(\mathbb R^{3}\times \mathbb R^{3})$,
$F_{0+s}^0\in L^{1}(\mathbb R^{3s}\times(\mathbb R^{3s}\setminus \mathbb{W}_{s}))$ and $g_{1+s} \in L^{\infty}(\mathbb R^{3(1+s)}\times(\mathbb R^{3(1+s)}\setminus \mathbb{W}_{1+s}))$,
then a non-perturbative solution of initial-value problem (\ref{NelBog1}),(\ref{eq:NelBog2})
is a sequence of the distribution functions $F_{1+s}(t,x,x_1,\ldots,x_s),\,s\geqslant0$,
represented by the following series \cite{GerRS}:
\begin{eqnarray}\label{F(t)}
   && F_{1+s}(t,x,x_1,\ldots,x_{s})=\sum\limits_{n=0}^{\infty}\frac{1}{n!}\int_{(\mathbb{R}^{3}\times\mathbb{R}^{3})^{n}}
      \rd x_{s+1}\ldots \rd x_{s+n}\,\mathfrak{A}_{1+n}(-t,\{\mathfrak{t},Y\},X\setminus Y)F_{1+0}^0(x)\nonumber\\
   &&{}\times F^0_{0+s+n}(x_1,\ldots,x_{s+n}) g_{1+s+n}(x, x_1,…,x_{s+n}),
\end{eqnarray}
where the generating evolution operator  $\mathfrak{A}_{1+n}(-t)$ is the $(n+1)$th-order cumulant of the isometric group of operators:
\begin{equation}\label{nLkymyl}
   \mathfrak{A}_{1+n}(-t,\{\mathfrak{t},Y\},X\setminus Y)=\sum\limits_{\texttt{P}:\,(\{\mathfrak{t},Y\},\,X\setminus Y)
     ={\bigcup\limits}_i X_i}(-1)^{|\texttt{P}|-1}(|\texttt{P}|-1)!\prod_{X_i\subset \texttt{P}}S_{|\theta(X_i)|}(-t,\theta(X_i)),
\end{equation}
where the following notations are used: $\{\mathfrak{t},Y\}$ is a set consisting of one element
$(\mathfrak{t},Y)$, $Y\equiv(1,\ldots,s)$, i.e., $|\{\mathfrak{t},Y\}|=1$, $\sum_\texttt{P}$
is a sum over all possible partitions $\texttt{P}$ of the set
$(\{\mathfrak{t},Y\},X\setminus Y)\equiv(\{\mathfrak{t},Y\},s+1,\ldots,s+n)$
into $|\texttt{P}|$ nonempty mutually disjoint subsets $X_i\in(\{\mathfrak{t},Y\},X\setminus Y)$,
the mapping $\theta$ is the declusterization mapping defined by the formula: $\theta(\{Y\},X\setminus Y)=X$. The group evolution operators $S_{1+n}(-t), \,\, n \geqslant 0$ are defined on a set of measurable functions $f_{1+n}$ defined on the phase space
$\mathbb R^{3(1+n)}\times(\mathbb R^{3(1+n)}\setminus \mathbb{W}_{1+n})$ by the formula:
\begin{eqnarray} \label{Sspher}
    &&\hskip-5mmS_{1+n}(-t,\mathfrak{t},1,\ldots,n)f_{1+n}(x,x_1,\ldots,x_{n})\nonumber\\
    &&{}\doteq\begin{cases}
       f_{1+n}\big(\texttt{X}(-t,x,x_1,\ldots,x_{n}),\texttt{X}_{1}(-t,x,x_1,\ldots,x_{n}),\ldots,\texttt{X}_{n}(-t,x,x_1,\ldots,x_{n})\big),
       \\ \qquad\qquad\qquad\qquad\qquad (x,x_1,\ldots,x_{n})\in(\mathbb R^{3(1+n)}\times(\mathbb R^{3(1+n)}\setminus \mathbb{W}_{1+n}))
       \setminus\mathbb{M}_{1+n}^0,\\0,\qquad\qquad\qquad\qquad\,\,\,\,\,\,\,(q,q_{1},\ldots,q_{n})\in \mathbb{W}_{1+n},
    \end{cases}
\end{eqnarray}
where $\texttt{X}_{i}(-t)$ is a phase trajectory of the $i$-th hard sphere of an environment
and $\texttt{X}(-t)$ is a phase trajectory of a tracer hard sphere constructed in \cite{CGP97}.
We note that the phase trajectories of a hard sphere system are defined almost everywhere on the
phase space $\mathbb R^{3(1+n)}\times(\mathbb R^{3(1+n)}\setminus \mathbb{W}_{1+n})$ beyond
the set $\mathbb{M}_{1+n}^0$ of the zero Lebesgue measure \cite{CGP97}.

Since the initial correlations are bounded functions, a solution to the Cauchy problem for the BBGKY hierarchy (\ref{NelBog1}), (\ref{eq:NelBog2}) exists, and the following statement  holds \cite{CGP97}, \cite{GerRS}. 

Let $F_{1+0}^0\in L^1(\mathbb{R}^{3}\times\mathbb{R}^{3})$ and let the initial distribution functions
of the environment belong to the space of integrable functions such that
$\sup_{n\geqslant0}\alpha^{-n}\|F^0_{0+n}\|_{L_n^1}$ $<+\infty$, where $\alpha>0$ is a parameter and the initial correlations $g_{1+n} \in L^{\infty}_{1+n}$.
Then, under the condition that $\alpha<\re^{-1}$, series (\ref{F(t)}) converges in the norm of the space
$L_{1+s}^1$ for an arbitrary $t\in \mathbb{R}^1$. If $F^0_{1+0}\in L^1_{1,0}$ and $F^0_{0+s+n}\in L_{s+n,0}^1$,
the sequence of functions (\ref{F(t)}) is a strong solution of the initial-value problem of the BBGKY hierarchy
(\ref{NelBog1}), (\ref{eq:NelBog2}) and for $F^0_{1+0}\in L^1_{1}$ and $F^0_{0+s+n}\in L_{s+n}^1$, it is a weak solution \cite{GerRS}.

We note that the non-perturbative solution (\ref{F(t)}) is transformed to the perturbative solution by means of an analog of the Duhamel formulas \cite{Ban06} applied to the cumulants (\ref{nLkymyl}) of groups of operators (\ref{Sspher}). It should be noted that it is precisely this structure of the non-perturbative solution (\ref{F(t)}) that enables us to construct kinetic cluster expansions for the cumulants (\ref{nLkymyl}) of the groups of operators (\ref{Sspher}), by means of which the kinetic evolution of an open system of hard spheres is described in the subsequent sections.

\section{Kinetic cluster expansions}\label{sec3}

Given that the initial reduced distribution functions (\ref{eq:NelBog2}) of the tracer hard sphere and the environment are independent, the Cauchy problem for the BBGKY hierarchy can be reformulated as a new Cauchy problem for a kinetic equation governing the reduced distribution function of the tracer hard sphere together with a sequence of explicitly defined functionals of the solution to this new Cauchy problem. 

To achieve this goal, we introduce the transformation of cumulants (\ref{nLkymyl})
that makes it possible to represent the reduced distribution functions (\ref{F(t)}) in the case of $s\geqslant 1$
in terms of expansions with respect to the reduced distribution function of a tracer hard sphere.

We expand the cumulants (\ref{nLkymyl}) of the groups of operators (\ref{Sspher}) into the following expansions:
\begin{eqnarray}\label{rrrl2}
&&\mathfrak{A}_{1+n}(-t,\{\mathfrak{t},Y\},X\setminus Y)F_{0+s+n}^0(x_1,\ldots,x_{s+n})
     g_{1+s+n}(x,x_1,\ldots,x_{s+n})F_{1+0}^0(x)\nonumber\\
   &&{}=\sum_{k=0}^{n}\frac{n!}{(n-k)!k!}\mathfrak{V}_{1+n-k}(t,\{\mathfrak{t},Y\},s+1,\ldots,s+n-k)
     \mathfrak{A}_{1+k}(-t,\mathfrak{t},s+n-k+1,\ldots,s+n) \nonumber\\
   &&{}\times F_{0+k}^0(x_{s+n-k+1},\ldots,x_{s+n})g_{1+k}(x,x_{s+n-k+1},\ldots,x_{s+n})F_{1+0}^0(x),\quad n\geqslant0,
\end{eqnarray}
where the set
$(\{\mathfrak{t},Y\},X\setminus Y)\equiv(\{\mathfrak{t},Y\},s+1,\ldots,s+n)$, $\{\mathfrak{t},Y\}$ is a set consisting of one element
$(\mathfrak{t},Y)$, $Y\equiv(1,\ldots,s)$, i.e., $|\{\mathfrak{t},Y\}|=1$, and the function $g_{1+s+n}$ is the initial correlation of the tracer hard sphere and the environment of hard spheres. 

We give a few examples of recurrence relations (\ref{rrrl2})
\begin{eqnarray*}
   &&\mathfrak{A}_{1}(-t,\{\mathfrak{t},Y\})F_{0+s}^0(x_1,\ldots,x_s)g_{1+s}(x,x_1,\ldots,x_s)F_{1+0}^0(x)=
     \mathfrak{V}_{1}(t,\{\mathfrak{t},Y\})\mathfrak{A}_{1}(-t,\mathfrak{t})F_{1+0}^0(x),\\
   &&\mathfrak{A}_{2}(-t,\{\mathfrak{t},Y\},s+1)F_{0+s+1}^0(x_1,\ldots,x_{s+1})g_{2+s}(x,x_1,\ldots,x_{s+1})F_{1+0}^0(x)\\
   &&{} =\mathfrak{V}_{2}(t,\{\mathfrak{t},Y\},s+1)\mathfrak{A}_1(-t,\mathfrak{t})F_{1+0}^0(x)\\
   &&{}+\mathfrak{V}_{1}(t,\{\mathfrak{t},Y\})\mathfrak{A}_{2}(-t,\mathfrak{t},s+1)F^0_{0+1}(x_{s+1})
     g_{2}(x,x_{s+1})F_{1+0}^0(x).
\end{eqnarray*}
By equating the corresponding evolution operators acting on the function $F_{1+0}^0(x)$, we obtain the solutions of these recurrence relations given by the following expansions:
\begin{eqnarray*}
   &&\mathfrak{V}_{1}(t,\{\mathfrak{t},Y\})=\mathfrak{A}_{1}(-t,\{\mathfrak{t},Y\})F_{0+s}^0(x_1,\ldots,x_s)
     g_{1+s}(x,x_1,\ldots,x_s)\mathfrak{A}_1(t,\mathfrak{t}),\\
   &&\mathfrak{V}_{2}(t,\{\mathfrak{t},Y\},s+1)=\mathfrak{A}_{2}(-t,\{\mathfrak{t},Y\},s+1)F^0_{0+s+1}(x_1,\ldots,x_{s+1})
     g_{2+s}(x,x_1,\ldots,x_{1+s})\mathfrak{A}_1(t,\mathfrak{t})\\
   &&{} -\mathfrak{A}_{1}(-t,\{\mathfrak{t},Y\})F_{0+s}^0(x_1,\ldots,x_s)
     g_{1+s}(x,x_1,\ldots,x_s)\mathfrak{A}_{1}(t,\mathfrak{t})
     \mathfrak{A}_2(-t,\mathfrak{t},s+1)F^0_{0+1}(x_{s+1})\\
   &&{} \times g_2(x,x_{s+1})\mathfrak{A}_1(t,\mathfrak{t}).
\end{eqnarray*}

In the general case, solutions of recurrence relations (\ref{rrrl2}), i.e., the $(1+n)$-th order
generating evolution operator $\mathfrak{V}_{1+n}(t)$, are given by the expansion ($s\geqslant1, n\geqslant0$):
\begin{eqnarray}\label{OB}
   &&\mathfrak{V}_{1+n}(t,\{\mathfrak{t},Y\},X\setminus Y)\doteq n!\,\sum_{k=0}^{n}(-1)^k\,\sum_{m_1=1}^{n}\ldots
       \sum_{m_k=1}^{n-m_1-\ldots-m_{k-1}}\frac{1}{(n-m_1-\ldots-m_k)!} \nonumber\\
   && {}\times\mathfrak{A}_{1+n-m_1-\ldots-m_k}(-t,\{\mathfrak{t},Y\},s+1,\ldots,s+n-m_1-\ldots-m_k) \nonumber \\
   &&{}\times F_{0+s+n-m_1-\ldots-m_k}^0(x_1,\ldots,x_{s+n-m_1-\ldots-m_k})
       g_{1+s+n-m_1-\ldots-m_k}(x,x_1,\ldots,x_{s+n-m_1-\ldots-m_k})  \nonumber \\
   &&{}\times\mathfrak{A}_1(t,\mathfrak{t})\prod_{j=1}^{k}\left(\frac{1}{m_j!}\,
       \mathfrak{A}_{1+m_j}(-t,\mathfrak{t},s+1+n-m_j-\ldots-m_k, \ldots,s+n-m_{j+1}-\ldots-m_{k})\right.\nonumber\\
   && {}\times F^0_{0+m_{j}}(x_{s+1+n-m_j-\ldots-m_k},\ldots,x_{s+n-m_{j+1}-\ldots-m_{k}})
       \nonumber\\
      &&\left. {}\times g_{1+m_{j}}(x,x_{s+1+n-m_j-\ldots-m_k},\ldots,x_{s+n-m_{j+1}-\ldots-m_{k}})\mathfrak{A}_1(t,\mathfrak{t})\right), 
\end{eqnarray}
where, in the case $j=k$, the expression $-m_{k+1}-m_k\equiv 0$. The last equality is proved by induction.

We note that the initial correlations and the reduced distribution functions of the environment  enter the structure of the operator (\ref{OB}), which determines their propagation in the process of evolution. It is important to emphasize that while the classical Boltzmann-Grad limit assumes asymptotic chaos, correlations naturally persist and propagate in hard sphere systems. The propagation of correlations and long-time dynamical fluctuations in hard-sphere dynamics have been rigorously analyzed using cumulant structures in \cite{GG22, GG2023PrIntM, BGSRS2023}.

\section{Reduced functionals of the state}\label{sec4}

In this section, we show that the states given in terms of the sequence $F(t)=(1,F_{1+0}(t,x),F_{1+1}(t,x,x_1),$ $\ldots, F_{1+s}(t,x,x_1,\ldots,x_s),\ldots)$ of the
reduced distribution functions (\ref{F(t)}) can be described within the framework of the sequence
$F(t\mid F_{1+0}(t))=(1,F_{1+0}(t,x),F_{1+1}(t,x,x_1\mid F_{1+0}(t)),\ldots$,
 $F_{1+s}(t,x,x_1,\ldots,$ $x_s\mid F_{1+0}(t)),\ldots)$
of the reduced functionals of the state $F_{1+s}(t,x,$ $x_1,\ldots,x_s\mid F_{1+0}(t)),s\geqslant1$, which
are explicitly defined with respect to the one-particle reduced distribution function of the tracer hard sphere $F_{1+0}(t,x)$.  Using kinetic cluster expansions (\ref{rrrl2}), we represent solution expansions (\ref{F(t)}) of
the BBGKY hierarchy (\ref{NelBog1}) in the case of $s\geqslant1$, in the form of the expansions with respect
to the one-particle reduced distribution function of the tracer hard sphere.

In the case of $s\geqslant1$ in every term of series (\ref{F(t)}), we expand cumulants of groups (\ref{nLkymyl})
into kinetic cluster expansions (\ref{rrrl2}). As a result of the transformation of the series over
the summation index $n$ and the sum over the index $k$ to the two-fold series, we obtain the following
equality:
\begin{eqnarray*}
   &&F_{1+s}(t,x,x_1,\ldots,x_{s})=
      \sum\limits_{n=0}^{\infty}\frac{1}{n!}\int_{(\mathbb{R}^{3}\times\mathbb{R}^{3})^{n}}
      \rd x_{s+1}\ldots \rd x_{s+n}\,\mathfrak{A}_{1+n}(-t,\{\mathfrak{t},Y\},X\setminus Y)F_{1+0}^0(x) \\
   &&{}\times F^0_{0+s+n}(x_1,\ldots,x_{s+n}) g_{1+s+n}(x,x_1,...,x_{s+n})\\
   &&{}=\sum\limits_{n=0}^{\infty}\frac{1}{n!}\int_{(\mathbb{R}^{3}\times\mathbb{R}^{3})^n}\rd x_{s+1}\ldots
      \rd x_{s+n}\,\mathfrak{V}_{1+n}(t,\{\mathfrak{t},Y\},X\setminus Y)
       \\
   &&{}\sum_{k=0}^{\infty}\frac{1}{k!}\int_{(\mathbb{R}^{3}\times \mathbb{R}^{3})^{k}}\rd x_{s+n+1}\ldots \rd x_{s+n+k} \mathfrak{A}_{1+k}(-t,\mathfrak{t},s+n+1,\ldots,s+n+k)F^0_{1+0}(x) \\
   &&{}\times F^0_{0+k}(x_{s+n+1},\ldots,x_{s+n+k})g_{1+k}(x,x_{s+n+1},\ldots,x_{s+n+k}).
\end{eqnarray*}
Taking into account the definition of the reduced distribution function (\ref{F(t)}) for $s=0$, we finally obtain the equality:
\begin{eqnarray}\label{FuncF}
   &&\hskip-15mmF_{1+s}(t,x,x_1,\ldots,x_{s})=\sum\limits_{n=0}^{\infty}\frac{1}{n!}\int_{(\mathbb{R}^{3}\times\mathbb{R}^{3})^n}\rd x_{s+1}\ldots
      \rd x_{s+n}\,\mathfrak{V}_{1+n}(t,\{\mathfrak{t},Y\},X\setminus Y)F_{1+0}(t,x) \nonumber \\
   &&{}=F_{1+s}(t,x,x_1,\ldots,x_s|F_{1+0}(t)),\quad s\geqslant1,
\end{eqnarray}
where the generating evolution operators $\mathfrak{V}_{1+n}(t),\,n\geqslant0,$ are defined by formula (\ref{OB})
as solutions of recurrence relations (\ref{rrrl2}).

We note that, in fact, the constructed functionals of states (\ref{FuncF}) describe all possible states of the open system of hard spheres, and also determine the mechanism of the propagation of initial correlations and the generation of correlations during the evolution.

If $F_{1+0}^0\in L^1(\mathbb{R}^{3}\times\mathbb{R}^{3})$, the initial correlations $g_{1+n} \in L^{\infty}_{1+n}$ and the initial data of the environment satisfy the conditions $\sup_{n\geqslant0}\alpha^{-n}\Vert{}F^0_{0+n}\Vert{}_{L_n^1} < +\infty$, then the reduced functionals of the state (\ref{FuncF}) exist provided that: $\alpha < \re^{-4}$, where the parameter $\alpha > 0$ is a dimensionless parameter proportional to the density of the environment. Since initial correlations are bounded functions, this assertion is proved similarly to the case of the absence of initial correlations between the tracer hard sphere and the environment \cite{GGmb}.

We emphasize that, by means of reduced functionals of the state (\ref{FuncF}), we can determine the average values of observables. In particular, if we have a $(1+k)$-ary reduced observable 
$B_{(1+k)}=(0,\ldots,0,b_{1+k}(x,x_1,\ldots,x_{k}),0,\ldots)$, its average value is defined by the formula:
\begin{equation*}
  \langle B_{(1+k)}\rangle(t)=\frac{1}{k!}\int_{(\mathbb{R}^{3}\times\mathbb{R}^{3})^{1+k}}
     \rd x\rd x_1\ldots \rd x_k b_{1+k}(x,x_1,\ldots,x_k)F_{1+k}(t,x,x_1,\ldots,x_k\mid F_{1+0}(t)).
\end{equation*}

\section{The  Fokker--Planck kinetic equation with initial correlation} \label{sec5}

In this section, we derive the kinetic equation for the reduced distribution function of the tracer hard sphere in the presence of initial correlations. To this end, we differentiate the reduced distribution function of the tracer hard sphere (\ref{F(t)}) in case $s=0$ and apply the kinetic cluster expansions (\ref{rrrl2}) of the cumulants of the operators (\ref{Sspher}).

In the case of $s=0$, the reduced distribution function (\ref{F(t)}) is defined by series:
\begin{eqnarray}\label{F1(t)}
   &&F_{1+0}(t,x)=\sum\limits_{n=0}^{\infty}\frac{1}{n!}\int_{(\mathbb{R}^{3}\times\mathbb{R}^{3})^{n}}
      \rd x_{1}\ldots \rd x_{n}\,\mathfrak{A}_{1+n}(-t,\mathfrak{t},1,\ldots,n)F_{1+0}^0(x)\nonumber \\
   && {}\times F^0_{0+n}(x_1,\ldots,x_{n})g_{1+n}(x,x_1,\ldots,x_n).
\end{eqnarray}

Taking into account that the following equalities for the cumulants of groups~(\ref{nLkymyl}) hold in the sense of norm convergence in the space of integrable functions, 
\begin{eqnarray*}
   &&\lim\limits_{t\rightarrow 0}\frac{1}{t}\,\mathfrak{A}_{1}(-t,\mathfrak{t})f_{1+0}(x)
     =\mathcal{L}^*_{1+0}f_{1+0}(x),\\
   &&\lim\limits_{t\rightarrow 0}\frac{1}{t}\int_{\mathbb{R}^3\times\mathbb{R}^3}
     \rd x_1\,\mathfrak{A}_{2}(-t,\mathfrak{t},1)f_{1+1}(x,x_1)
     =\int_{\mathbb{R}^3\times \mathbb{R}^3}\rd x_1\mathcal{L}^*_{\mathrm{int}}(\mathfrak{t},1)f_{1+1}(x,x_1),\\
   &&\lim\limits_{t\rightarrow 0}\frac{1}{t}
     \int_{\mathbb{R}^{3n}\times\mathbb{R}^{3n}}
     \rd x_1\ldots \rd x_{n}\,\mathfrak{A}_{1+n}(-t,\mathfrak{t},1,\ldots,n)f_{1+n}=0,\quad n\geqslant2,
\end{eqnarray*}
where $f_{1+0}\in L_0^1(\mathbb{R}^3\times\mathbb{R}^3)$ and $f_{1+n}\in L_0^1(\mathbb{R}^{3(1+n)}\times\mathbb{R}^{3(1+n)})$,
and the operators $\mathcal{L}^*_{1+0}$ and $\mathcal{L}_{\mathrm{int}}^*(\mathfrak{t},1)$ are defined by formulas
(\ref{OperL}) and (\ref{aLint}), respectively. Then, differentiating expression~(\ref{F1(t)}) with respect to the time variable
in the sense of pointwise convergence in the space
$L^{1}(\mathbb{R}^3\times\mathbb{R}^3)$, we obtain the following
\begin{eqnarray}\label{de}
  &&\frac{\partial}{\partial t}F_{1+0}(t,x)=
     -\langle \frac{p}{M},\frac {\partial}{\partial q}\rangle F_{1+0}(t,x)+
     \int_{\mathbb{R}^3\times\mathbb{R}^3}\rd x_1\mathcal{L}^*_{\mathrm{int}}(\mathfrak{t},1)
     \sum\limits_{n=0}^{\infty}\frac{1}{n!}\int_{(\mathbb{R}^{3}\times\mathbb{R}^{3})^{n}}\rd x_{2}\ldots \rd x_{n+1} \nonumber \\
  &&{}\times\mathfrak{A}_{1+n}(-t,\{\mathfrak{t},1\},2,\ldots,n+1)F_{1+0}^0(x)F_{0+n+1}^0(x_1,\ldots,x_{n+1})
     g_{2+n}(x,x_1,\ldots,x_{n+1}).
\end{eqnarray}
To obtain a closed equation for the reduced distribution function of the tracer hard sphere, we perform the following steps. We represent the second term on the right-hand side of the equality (\ref{de}) in terms of the reduced
distribution function (\ref{F1(t)}) of the tracer hard sphere. 
We expand the cumulants (\ref{nLkymyl}) in series~(\ref{F1(t)}) into kinetic cluster expansions~(\ref{rrrl2})
for the case $s=1$. We then transform the series over $n$ and the sum over
$k$ into a double series. As a result, the following equality holds:
\begin{eqnarray}\label{scint}
&&\sum\limits_{n=0}^{\infty}\frac{1}{n!}\int_{(\mathbb{R}^{3}\times\mathbb{R}^{3})^{n}}
     \rd x_{2}\ldots \rd x_{n+1}\,\mathfrak{A}_{1+n}(-t,\{\mathfrak{t},1\},2,\ldots,n+1)F_{1+0}^0(x) \nonumber \\
  &&{}\times F_{0+n+1}^0(x_1,\ldots,x_{n+1})g_{2+n}(x,x_1,\ldots,x_{n+1})\nonumber \\
  &&{}=\sum\limits_{n=0}^{\infty}\frac{1}{n!}\sum_{k=0}^{\infty}\frac{1}{k!}
     \int_{(\mathbb{R}^{3}\times\mathbb{R}^{3})^{n+k}}\rd x_{2}\ldots \rd x_{n+1+k}
     \mathfrak{V}_{1+n}(t,\{\mathfrak{t},1\},2,\ldots,n+1)\nonumber \\
  &&{}\times \mathfrak{A}_{1+k}(-t,\mathfrak{t},n+2,\ldots,1+n+k)F_{1+0}^0(x)\nonumber\\
     &&{}\times F^0_{0+k}(x_{2+n},\ldots,x_{1+n+k})g_{1+k}(x,x_{2+n},\ldots,x_{1+n+k}).
\end{eqnarray}

Using equalities (\ref{de}) and (\ref{scint}), taking into account the representation (\ref{F(t)}) of the function $F_{1+0}(t,x)$ and the definition  (\ref{aLint})
of the operator $\mathcal{L}_{\mathrm{int}}^*(\mathfrak{t},1)$, we finally derive, for $t\geqslant0$
\begin{eqnarray}\label{GFPE}
   &&\frac{\partial}{\partial t}F_{1+0}(t,x)=-\Big\langle\frac{p}{M},\frac{\partial}{\partial q}\Big\rangle F_{1+0}(t,x) \nonumber \\
   &&{}+\sigma^2\sum_{n=0}^{\infty}\frac{1}{n!}\int_{\mathbb{R}^3\times\mathbb{S}^2_{0,+}}\rd p_1 \rd\eta
      \int_{(\mathbb{R}^{3}\times\mathbb{R}^{3})^{n}}\rd x_2\ldots \rd x_{n+1}\Big\langle\eta,\big(\frac{p}{M}-
      \frac{p_1}{m}\big)\Big\rangle  \nonumber\\
   &&{}\times \big(\mathfrak{V}_{1+n}(t,\{\mathfrak{t}^{*},1^{*}_{-}\},2,\ldots,n+1)
      F_{1+0}(t,q,p^{*})-\mathfrak{V}_{1+n}(t,\{\mathfrak{t},1_{+}\},2,\ldots,n+1)F_{1+0}(t,x)\big).
\end{eqnarray}
The $(1+n)$th-order evolution operator of the collision integral in the kinetic equation (\ref{GFPE})
is determined by the expansion:
%
\begin{eqnarray}\label{OB2}
	&&\hskip-10mm\mathfrak{V}_{1+n}(t,\{\mathfrak{t}^{\sharp},1_{\mp}^{\sharp}\},2,\ldots,n+1)F_{1+0}(t,q,p^{\sharp})\nonumber\\
	&&{}\doteq n!\,\sum_{k=0}^{n}(-1)^k\,\sum_{m_1=1}^{n}\ldots
	\sum_{m_k=1}^{n-m_1-\ldots-m_{k-1}}\frac{1}{(n-m_1-\ldots-m_k)!}\nonumber\\
	&&{}\times \mathfrak{A}_{1+n-m_1-\ldots-m_k}(-t,\{\mathfrak{t}^{\sharp},1^{\sharp}_{\mp}\},2,\ldots,1+n-m_1-\ldots-m_k)\nonumber\\
	&& {}\times F_{0+1+n-m_1-\ldots-m_k}^0(q\mp\sigma\eta,p_1^{\sharp},x_2,\ldots,x_{1+n-m_1-\ldots-m_k})
	\nonumber\\
	&& {}\times g_{2+n-m_1-\ldots-m_k}(q,p^{\sharp},q\mp\sigma\eta,p_1^{\sharp},x_2\ldots,x_{1+n-m_1-\ldots-m_k})\mathfrak{A}_1(t,\mathfrak{t}^{\sharp})
	\nonumber\\
	&& {}\times
	\prod_{j=1}^{k}\Bigl(\frac{1}{m_j!}\,\mathfrak{A}_{1+m_j}(-t,\mathfrak{t}^{\sharp},2+n-m_j-\ldots-m_k,\ldots,1+n-m_{j+1}-\ldots-m_{k})\nonumber\\
	&&{}\times F^0_{0+m_j}(x_{2+n-m_j-\ldots-m_k},\ldots,x_{1+n-m_{j+1}-\ldots-m_{k}})\nonumber\\
	&& {}\times g_{1+m_{j}}(q,p^{\sharp},x_{2+n-m_j-\ldots-m_k},\ldots,x_{1+n-m_{j+1}-\ldots-m_{k}}) \mathfrak{A}_1(t,\mathfrak{t}^{\sharp})\Bigr)F_{1+0}(t,q,p^{\sharp}),
\end{eqnarray}
where the indices $(\mathfrak{t}^{\sharp},1_{\mp}^{\sharp})$ denote that the evolution operator acts on the phase points $(q,p^{\sharp})$ and $(q\mp\sigma\eta,p_1^{\sharp})$, respectively.

The collision integral series converges in the sense of convergence in norm in the space $L^{1}(\mathbb{R}^3\times\mathbb{R}^3)$ provided that $\alpha<\re^{-4}$, where the parameter $\alpha$ satisfies the estimate $\sup_{n\geqslant0}\alpha^{-n}\|F^0_{0+n}\|_{L_n^1}$ $<+\infty$. 

We interpret the constructed identity for the reduced distribution function of the tracer hard sphere
as the generalized Fokker--Planck kinetic equation for the tracer hard sphere in the environment of identical hard spheres that takes into account the initial correlations between these subsystems.

It should be noted that equation (\ref{GFPE}) was also derived from the dynamics of observables of an open system of hard spheres \cite{GG15}. In the absence of initial correlations, the kinetic equation for the tracer hard sphere was derived in \cite{GGmb}.

We proceed to analyze the structure of the constructed Fokker--Planck collision integral 
(the second term on the right-hand side of equation (\ref{GFPE})), in particular, we study the first term of its expansion 
\begin{equation*}\label{colint1}
\mathcal{I}_{GFPE}^{(0)}=\sigma^2\int_{\mathbb{R}^3\times\mathbb{S}_{0,+}^2}\rd p_1\rd\eta \Big\langle\eta,\left(\frac{p}{M}-
     \frac{p_1}{m}\right)\Big\rangle\left(\mathfrak{V}_{1}(t,\{\mathfrak{t}^{*},1^{*}_{-}\})F_{1+0}(t,q,p^*)-\mathfrak{V}_{1}(t,\{\mathfrak{t},1_{+}\})F_{1+0}(t,x)\right).
\end{equation*}
Applying the Duhamel equation \cite{Ban06} to the operator $\mathfrak{A}_{1}(-t,\{\mathfrak{t},Y\})$ in (\ref{OB}) for $n=0$, we obtain 
\begin{eqnarray*}\label{Duamel}
&& S_2(-t,\mathfrak{t},1)f_2(x,x_1)=S_1(-t,\mathfrak{t})S_1(-t,1)f_2(x,x_1) \\
  && {}+\int_0^t\rd\tau S_1(-t+\tau,\mathfrak{t})S_1(-t+\tau,1)
     \mathcal{L}^*_{\mathrm{int}}(\mathfrak{t},1)S_2(-\tau,\mathfrak{t},1)f_2(x,x_1),
\end{eqnarray*}
where the operator $\mathcal{L}_{\mathrm{int}}^*(\mathfrak{t},1)$ is defined by formula (\ref{aLint}) on
$f_2\in L_{1+1,0}^1$, then the expression $\mathcal{I}_{GFPE}^{(0)}$ is represented in the form:
\begin{eqnarray*}\label{colint12}
  && \mathcal{I}_{GFPE}^{(0)}=\sigma^2\int_{\mathbb{R}^3\times\mathbb{S}_{0,+}^2}\rd p_1\rd\eta \Big\langle\eta,
     \left(\frac{p}{M}-\frac{p_1}{m}\right)\Big\rangle \Big(S_1(-t,\mathfrak{t}^*)S_1(-t,1_{-}^*)F^0_{0+1}(q-\sigma\eta,p_1^*)  \\
  &&{}\times g_{1+1}(q,p^*,q-\sigma\eta,p_1^*)S_1(t,\mathfrak{t}^*)F_{1+0}(t,q,p^*) \\
  &&{}-S_1(-t,\mathfrak{t})S_1(-t,1_{+})g_{1+1}(x,q+\sigma\eta,p_1)F^0_{0+1}(q+\sigma\eta,p_1)S_1(t,\mathfrak{t})F_{1+0}(t,x) \\
  && {}+\int_0^t\rd\tau \big(S_1(-t+\tau,\mathfrak{t}^*)S_1(-t+\tau,1_{-}^*)\mathcal{L}^*_{\mathrm{int}}(\mathfrak{t}^*,1_{-}^*)S_2(-\tau,\mathfrak{t}^*,1_{-}^*)
     F_{0+1}^0(q-\sigma\eta,p_1^*) \\
  &&{}\times g_{1+1}(q,p^*,q-\sigma\eta,p_1^*)S_1(t,\mathfrak{t}^*)F_{1+0}(t,q,p^*)-S_1(-t+\tau,\mathfrak{t})S_1(-t+\tau,1_{+})
     \mathcal{L}_{\mathrm{int}}^*(\mathfrak{t},1_{+})  \\
     && {}\times S_2(-\tau,\mathfrak{t},1_{+})
     F_{0+1}^0(q+\sigma\eta,p_1)g_{1+1}(x,q+\sigma\eta,p_1)S_1(t,\mathfrak{t})F_{1+0}(t,x)\big)\Big).
\end{eqnarray*}

We note that in the absence of initial correlations, i.e., $g_{1+n}=1$, the first term, $\mathcal{I}_{GFPE}^{(0)}$, of the generalized Fokker--Planck equation coincides with the collision integral of the Fokker--Planck equation established by M.~M.~Bogolyubov \cite{Bog1978} within the framework of perturbation theory.

In terms of reduced functionals of the state (\ref{FuncF}), the Cauchy problem for the generalized Fokker--Planck kinetic equation is represented in the form:
\begin{eqnarray}\label{Ffpe}
 &&\frac{\partial}{\partial t}F_{1+0}(t,x)=-\Big\langle\frac{p}{M},\frac{\partial}{\partial q}\Big\rangle F_{1+0}(t,x)+\sigma^{2}\int_{\mathbb {R}^3\!\times\mathbb{S}_{0,+}^{2}}
       \rd p_{1}\rd\eta\,\left\langle\eta,\left(\frac{p}{M}-\frac{p_{1}}{m}\right)\right\rangle \nonumber\\
    &&{}\times \big(F_{1+1}(t,q,p^*,q-\sigma\eta,p_{1}^*\mid F_{1+0}(t))
       -F_{1+1}(t,x,q+\sigma\eta,p_{1}\mid F_{1+0}(t))\big), \\
    \label{IFPE}
    &&{}F_{1+0}(t)_{\mid t=0}=F_{1+0}^0(x).
\end{eqnarray}

The following statement is true: 

\begin{theorem}
Let $F_{1+0}^0\in L^1(\mathbb{R}^{3}\times\mathbb{R}^{3})$, the initial distribution functions of the environment
such that $\sup_{n\geqslant0}\alpha^{-n}\|F^0_{0+n}\|_{L_n^1}$ $<+\infty$,
where $\alpha>0$ is the dimensionless parameter proportional to the density of the environment, and $g_{1+s} \in L^{\infty}(\mathbb R^{3(s+1)}\times(\mathbb R^{3(s+1)}\setminus \mathbb{W}_{s+1}))$.
Then, if $\alpha<\re^{-4}$, for $t\in\mathbb{R}$ a solution of the Cauchy problem of the generalized Fokker--Planck equation (\ref{Ffpe}),(\ref{IFPE})
in the space of integrable functions $L^{1}(\mathbb{R}^3\times\mathbb{R}^3)$ exists and is determined by the series:
\begin{equation}\label{ske}
   F_{1+0}(t,x)=\sum\limits_{n=0}^{\infty}\frac{1}{n!}\int_{(\mathbb{R}^3\times\mathbb{R}^3)^n}\rd x_1\ldots \rd x_{n}\,
     \mathfrak{A}_{1+n}(-t)F_{1+0}^0(x)F_{0+n}^0(x_1,\ldots,x_{n})g_{1+n}(x,x_1,\ldots,x_n),
\end{equation}
where the generating operators $\mathfrak{A}_{1+n}(-t),\,n\geqslant0,$ are cumulants (\ref{nLkymyl}) of groups of operators (\ref{Sspher}). For initial data $F_{1+0}^0\in{L}^{1}_{0}(\mathbb{R}^3\times\mathbb{R}^3)$
and $F_{0+n}^0\in{L}^{1}_{0}(\mathbb{R}^{3n}\times\mathbb{R}^{3n})$ it is a strong solution
and for an arbitrary initial data $F_{1+0}^{0}\in L^{1}(\mathbb{R}^3\times\mathbb{R}^3)$ and
$F_{0+n}^0\in{L}^{1}(\mathbb{R}^{3n}\times\mathbb{R}^{3n})$ it is a weak solution.
\end{theorem}

    Let $F_{1+0}^0\in L^{1}_0(\mathbb R^{3}\times \mathbb R^{3})$,
$F_{0+s}^0\in L^{1}_0(\mathbb R^{3s}\times(\mathbb R^{3s}\setminus \mathbb{W}_{s}))$ and $g_{1+s} \in L^{\infty}(\mathbb R^{3(s+1)}\times(\mathbb R^{3(s+1)}\setminus \mathbb{W}_{s+1}))$. The series (\ref{ske}) converges in the norm
of the space of integrable  functions provided that $\alpha<\re^{-4}$. The proof of this estimate is analogous to that given in \cite{GGmb}.  

We use the result of differentiation with respect to the time variable of the expression (\ref{ske}) in the sense of pointwise
convergence in the space $L^{1}$ as shown in this section above. Then, for
$F_{1+0}^0\in L^{1}_{0}(\mathbb{R}^3\times\mathbb{R}^3)$, it holds that
\begin{eqnarray}\label{sts}
  &&\lim_{\Delta t\rightarrow 0}\int_{\mathbb{R}^3\times\mathbb{R}^3}\rd x
     \Big|\frac{1}{\Delta t}\big(F_{1+0}(t+\Delta t,x)-F_{1+0}(t,x)\big)\nonumber \\
  &&{}-\Big(-\Big\langle \frac{p}{M},\frac{\partial}{\partial q}\Big\rangle F_{1+0}(t,x)
     +\sum\limits_{n=0}^{\infty}\frac{1}{n!}\int_{\mathbb{R}^3\times\mathbb{R}^3}\rd x_{1}
     \mathcal{L}_{\mathrm{int}}^*(\mathfrak{t},1) \nonumber \\
  &&{}\times \int_{(\mathbb{R}^{3}\times\mathbb{R}^{3})^{n}}\rd x_2\ldots \rd x_{n+1}
     \mathfrak{V}_{1+n}\big(t,\{\mathfrak{t},1\},2,\ldots,n+1\big)F_{1+0}(t,x)\Big)\Big|=0,
\end{eqnarray}
where the operator $\mathcal{L}^*_{\mathrm{int}}(\mathfrak{t},1)$ is defined by formula (\ref{aLint}) and the function $F_{1+0}(t,x)$ is a
determined series~(\ref{ske}).
The validity of equality (\ref{sts}) means that a strong solution of initial-value problem (\ref{Ffpe})--(\ref{IFPE})
is given by series (\ref{ske}).

Let us prove that in the case of initial data $F_{1+0}^0\in L^{1}(\mathbb R^{3}\times \mathbb R^{3})$,
$F_{0+s}^0\in L^{1}(\mathbb R^{3s}\times(\mathbb R^{3s}\setminus \mathbb{W}_{s}))$ and $g_{1+s} \in L^{\infty}(\mathbb R^{3(s+1)}\times(\mathbb R^{3(s+1)}\setminus \mathbb{W}_{s+1}))$,
a weak solution of the initial-value problem of the generalized Fokker -- Planck equation
is represented by series (\ref{ske}). For this purpose, we introduce the functional
\begin{equation}\label{funcc}
  (\varphi_{1+0},F_{1+0}(t))\doteq\int_{\mathbb{R}^3\times\mathbb{R}^3}\rd x\varphi_{1+0}(x)F_{1+0}(t,x),
\end{equation}
where $\varphi_{1+0}\in L_0(\mathbb{R}^3\times\mathbb{R}^3)$
is a continuously differentiable bounded function with compact support and the function $F_{1+0}(t)$ is
defined by series (\ref{ske}) which is convergent series in the norm of the space
$L^{1}(\mathbb{R}^3\times\mathbb{R}^3)$. This functional exists since
the function $F_{1+0}(t)$ is integrable and $\varphi_{1+0}$ is a bounded function.

Using expansion (\ref{ske}), we transform  functional (\ref{funcc}) as follows
\begin{eqnarray*}\label{funk-gN}
  &&(\varphi_{1+0},F_{1+0}(t))\\
  &&{}=\sum\limits_{n=0}^{\infty}\frac{1}{n!}\,
      \int_{(\mathbb{R}^3\times\mathbb{R}^3)^{n+1}}\,\rd x \rd x_1\ldots \rd x_{n}\varphi_{1+0}(x)
      \mathfrak{A}_{1+n}(-t)F_{1+0}^0(x)F_{0+n}^0(x_1,\ldots,x_{n})g_{1+n}(x,x_1,\ldots,x_n)\\
   &&{}=\sum\limits_{n=0}^{\infty}\frac{1}{n!}\int_{(\mathbb{R}^3\times\mathbb{R}^3)^{n+1}}
      \rd x \rd x_1\ldots \rd x_{n}\mathfrak{A}_{1+n}(t)\varphi_{1+0}(x)F_{1+0}^0(x)F_{0+n}^0(x_1,\ldots,x_{n})g_{1+n}(x,x_1,\ldots,x_n),
\end{eqnarray*}
where the cumulant $\mathfrak{A}_{1+n}(t) = \mathfrak{A}_{1+n}(t,\mathfrak{t},1,2,\ldots,n),\,n\geqslant0$ is adjoint to the cumulant $\mathfrak{A}_{1+n}(-t)=\mathfrak{A}_{1+n}(-t,\mathfrak{t},1,2,\ldots,n),\,n\geqslant0,$
in the sense of functional (\ref{funcc}). For $F_{1+0}^0\in L^{1}(\mathbb R^{3}\times \mathbb R^{3})$,
$F_{0+s}^0\in L^{1}(\mathbb R^{3s}\times(\mathbb R^{3s}\setminus \mathbb{W}_{s}))$, $g_{1+s} \in L^{\infty}(\mathbb R^{3(s+1)}\times(\mathbb R^{3(s+1)}\setminus \mathbb{W}_{s+1}))$ and
$\varphi_{1+0}\in L_0(\mathbb{R}^3\times\mathbb{R}^3)$, in the sense of weak convergence in the space
$L^1(\mathbb{R}^3\times\mathbb{R}^3)$, the following equality holds
\begin{eqnarray}\label{d_funk-d}
  &&\hskip-15mm\lim\limits_{\Delta t\rightarrow0}\sum\limits_{n=0}^{\infty}\frac{1}{n!}\,
     \int_{(\mathbb{R}^3\times\mathbb{R}^3)^{n+1}}\,\rd x \rd x_1\ldots \rd x_{n}
     \frac{1}{\Delta t}\big(\mathfrak{A}_{1+n}(t+\Delta t) \nonumber \\
  &&{}-\mathfrak{A}_{1+n}(t)\big)\varphi_{1+0}(x)F_{1+0}^0(x)F_{0+n}^0(x_1,\ldots,x_{n})g_{1+n}(x,x_1,\ldots,x_n)\nonumber\\  
  &&{}=(\mathcal{L}_{1+0}\varphi_{1+0},F_{1+0}(t))+
     \sum\limits_{n=1}^{\infty}\frac{1}{n!}\int_{(\mathbb{R}^3\times\mathbb{R}^3)^{n+2}}\rd x \rd x_1\ldots \rd x_{n+1}
     \mathcal{L}_{\mathrm{int}}(\mathfrak{t},1)\varphi_{1+0}(x)\nonumber\\
  &&{}\times \mathfrak{A}_{1+n}(-t,\{\mathfrak{t},1\},2,\ldots,n+1) F_{1+0}^0(x)F_{0+n+1}^0(x_1,\ldots,x_{n+1})g_{2+n}(x,x_1,\ldots,x_{n+1}).
\end{eqnarray}
In the obtained expression (\ref{d_funk-d}), the operator $\mathcal{L}_{1+0}$ is adjoint to the operator $\mathcal{L}_{1+0}^*$ and it is defined on $L_0(\mathbb{R}^{3}\times\mathbb{R}^{3})$
by the formula $\mathcal{L}_{1+0}\varphi_{1+0}(x) \doteq \langle \frac{p}{M},\frac{\partial}{\partial q}\rangle\varphi_{1+0}(x)$.
The operator $\mathcal{L}_{\mathrm{int}}(\mathfrak{t},1)$ is adjoint to the operator
$\mathcal{L}_{\mathrm{int}}^*(\mathfrak{t},1)$ and it is defined on $L_0(\mathbb{R}^{6}\times(\mathbb{R}^{6}\setminus \mathbb{W}_2))$
by the formula
\begin{eqnarray}\label{dLint}
  &&\int_{(\mathbb{R}^3\times\mathbb{R}^3)^2}\rd x \rd x_1
     \mathcal{L}_{\mathrm{int}}(\mathfrak{t},1)\varphi_{1+1}(x,x_1)\doteq
     \sigma^{2}\int_{\mathbb{R}^3\times\mathbb{R}^3}\rd x\int_{\mathbb{R}^3\times S^2_{0,+}}\rd p_1
     \rd\eta\Big\langle\eta,\frac{p}{M}-\frac{p_1}{m}\Big\rangle \nonumber\\ \nonumber\\
  &&{}\times \big(\varphi_{1+1}(q,p^*,q+\sigma\eta,p_{1}^*)-\varphi_{1+1}(q,p,q+\sigma\eta,p_{1})\big).
\end{eqnarray}
For $F_{1+0}^{0}\in L^{1}(\mathbb{R}^3\times \mathbb{R}^3)$ and
$\varphi_{1+0}\in L_0(\mathbb{R}^3\times\mathbb{R}^3)$,  the limit functionals (\ref{d_funk-d}) exist.
Using kinetic cluster expansions (\ref{rrrl2}), we transform the second functional in (\ref{d_funk-d}) to the form
\begin{eqnarray}\label{d_funk-dn}
  &&\sum\limits_{n=1}^{\infty}\frac{1}{n!}
     \int_{(\mathbb{R}^3\times\mathbb{R}^3)^{n+2}}\rd x \rd x_1\ldots \rd x_{n+1}\mathcal{L}_{\mathrm{int}}(\mathfrak{t},1)
     \varphi_{1+0}(x)\mathfrak{A}_{1+n}(-t,\{\mathfrak{t},1\},2,\ldots,n+1)\nonumber  \\
  &&{}\times F_{1+0}^0(x)F_{0+n}^0(x_1,\ldots,x_{n+1})g_{2+n}(x,x_1,\ldots,x_{n+1})
     =\sum\limits_{n=0}^{\infty}\frac{1}{n!}\int_{(\mathbb{R}^3\times\mathbb{R}^3)^{2}}\rd x \rd x_1
     \mathcal{L}_{\mathrm{int}}(\mathfrak{t},1)\varphi_{1+0}(x)\nonumber \\
&&{}\times \int_{(\mathbb{R}^3\times\mathbb{R}^3)^{n}}\rd x_2\ldots \rd x_{n+1}
     \mathfrak{V}_{1+n}\big(t,\{\mathfrak{t},1\},2,\ldots,n+1\big)F_{1+0}(t,x).
\end{eqnarray}

Therefore, in consequence of equalities (\ref{d_funk-d}), (\ref{d_funk-dn}) and taking into account the definition of the functional (\ref{FuncF}), for functional
(\ref{funcc}), we obtain the equality
\begin{equation}\label{d_weak-gFP}
  \frac{\rd}{\rd t}(\varphi_{1+0},F_{1+0}(t))=(\mathcal{L}_1\varphi_{1+0},F_{1+0}(t))+\int_{(\mathbb{R}^{3}\times\mathbb{R}^{3})^2}\rd x \rd x_1\mathcal{L}_{\mathrm{int}}(\mathfrak{t},1)\varphi_{1+0}(x)
    F_{1+1}(t,x,x_1 | F_{1+0}(t)).
\end{equation}

This equality (\ref{d_weak-gFP}) means that series (\ref{ske}) for arbitrary initial data
$F_{1+0}^{0}\in L^{1}(\mathbb{R}^3\times \mathbb{R}^3)$ is a weak solution of the Cauchy problem
for the generalized Fokker--Planck equation with initial correlations (\ref{Ffpe})--(\ref{IFPE}).

\section{Conclusion} \label{sec6}

In this paper, a rigorous approach to the kinetic description of an open system of hard spheres with initial correlations is developed. Based on the kinetic cluster expansions (\ref{rrrl2}) for the cumulants~(\ref{nLkymyl}) of groups of evolution operators (\ref{Sspher}), it is proved that the evolution of states determined by the Cauchy problem for the BBGKY hierarchy of an open system of hard spheres is equivalent to the evolution of the one-particle reduced distribution function of the tracer hard sphere, which is a solution of the established generalized Fokker--Planck equation, together with functionals of state of this solution. Thus, an alternative method for describing the evolution of the states of the tracer hard sphere in the environment of many hard spheres is established, based on the non-Markovian Fokker--Planck kinetic equation with initial correlations (\ref{Ffpe}). The developed approach does not involve any approximations and provides an exact description of the kinetic evolution of an open system of hard spheres. A theorem on the existence of a global solution to the Cauchy problem for the generalized Fokker--Planck equation with initial correlations (\ref{Ffpe}), (\ref{IFPE}) is proved.

An essential feature of the constructed description is the explicit account of initial correlations between the tracer hard sphere and the particles of the environment. The initial correlation functions enter the structure of the kinetic cluster expansions and, consequently, the reduced functionals of state and the generalized Fokker--Planck collision integral. We remark that the obtained reduced functionals of the state describe not only the propagation of the initial correlations but also the generation of new correlations during the evolution of the system.

In the absence of initial correlations, the constructed kinetic equation reduces to the previously obtained generalized Fokker--Planck equation for an open system of hard spheres. Moreover, the structure of the generalized equation provides a basis for the derivation of particular kinetic equations of Markovian type in appropriate scaling limits or within suitable approximations \cite{Sp91,BSR2016}. In particular, we note that, in the Markovian approximation, the generalized Fokker--Planck collision integral in the spatially homogeneous case has a more general structure than the canonical collision integral of the Fokker--Planck equation~\cite{Risken1996}.

Therefore, the results obtained extend the rigorous kinetic description of open many-particle systems to the case of correlated initial states and provide a framework for investigating the influence of initial correlations on the subsequent kinetic evolution of the tracer particle and its interaction with the environment.

\bibliographystyle{cmpj}
\bibliography{cmpjxampl}

\begin{thebibliography}{10}
\providecommand{\url}[1]{\texttt{#1}}
\providecommand{\urlprefix}{URL }
\expandafter\ifx\csname urlstyle\endcsname\relax
  \providecommand{\doi}[1]{doi:\discretionary{}{}{}#1}\else
  \providecommand{\doi}{doi:\discretionary{}{}{}\begingroup
  \urlstyle{rm}\Url}\fi
\providecommand{\eprint}[2][]{\url{#2}}

\bibitem{CGP97}
Cercignani~C., Gerasimenko~V.~I., Petrina~D.~Y., Many-particle Dynamics and
  Kinetic Equations, Springer, Kluwer Acad. Publ., Dordrecht, 2012,
  \doi{10.1007/978-94-011-5558-8}.

\bibitem{Sp91}
Spohn~H., Large Scale Dynamics of Interacting Particles, Springer-Verlag,
  Berlin, 1991, \doi{10.1007/978-3-642-84371-6}.

\bibitem{B72}
Boltzmann~L.~E., Sitzungsber. Akad. Wiss., 1872, \textbf{66}, 275--370.

\bibitem{E22}
Enskog~D., K. Sven. Vetenskapsakad. Handl., 1922, \textbf{63}, No.~4, 3--44.

\bibitem{Resi1977}
Resibois~P., De~Leener~M., Classical Kinetic Theory of Fluids, John Wiley \&
  Sons, New York, 1977.

\bibitem{Han2013}
Hansen~J.~P., McDonald~I.~R., Theory of Simple Liquids: With Applications to
  Soft Matter, Academic Press, 4 edn., 2013, \doi{10.1016/C2010-0-66723-X}.

\bibitem{GG15}
Gerasimenko~V.~I., Gapyak~I.~V., Bukovina Math. J., 2015, \textbf{3}, No. 3--4,
  52--58.

\bibitem{BrP2002}
Breuer~H.-P., Petruccione~F., The Theory of Open Quantum Systems, Oxford
  University Press, Oxford, 2002,
  \doi{10.1093/acprof:oso/9780199213900.001.0001}.

\bibitem{GV2015}
Gerasimenko~V.~I., Carpathian Math. Publ., 2015, \textbf{7}, No.~1, 38--48,
  \doi{10.15330/cmp.7.1.38-48}.

\bibitem{PazSilva2019}
Paz-Silva~G.~A., Hall~M.~J.~W., Wiseman~H.~M., Phys. Rev. A, 2019,
  \textbf{100}, No.~4, 042120, \doi{10.1103/PhysRevA.100.042120}.

\bibitem{Fokker1914}
Fokker~A.~D., Ann. Phys., 1914, \textbf{348}, No.~5, 810--820,
  \doi{10.1002/andp.19143480507}.

\bibitem{Planck1917}
Planck~M., Further Studies on the Thermal Equilibrium of Gas Molecules, History
  of Modern Physical Sciences, Vol.~1, Sitzungsber. K. Preuss. Akad. Wiss.,
  2003, \doi{10.1142/9781848161337_0015}.

\bibitem{BogolyubovKrylov1939}
Bogolyubov~N.~N., Krylov~N.~M., Zapiski Kafedry Math. Phys. Acad. Sci. USSR,
  1939, \textbf{4}, 81--157, (in Ukrainian).

\bibitem{Bogolyubov1945}
Bogolyubov~N.~N., On Some Statistical Methods in Mathematical Physics, Acad.
  Sci. USSR, Kyiv, 1945, (in Russian).

\bibitem{Bog1978}
Bogolyubov~M.~M., Sov. J. Particles Nucl., 1978, \textbf{9}, No.~4, 501--579.

\bibitem{GGmb}
Gerasimenko~V.~I., Gapyak~I.~V., Math. Bulletin Shevchenko Sci. Soc., 2012,
  \textbf{9}, 23--43.

\bibitem{Vill2026}
Villani~C., Preprint \arxiv{2608.14904}, 2026.

\bibitem{gap2023US}
Gapyak~I.~V., In: Conference Proceedings. US-Ukraine Quantum Forum 2023, 8--11.

\bibitem{G14}
Gapyak~I.~V., Proc. Inst. Math. NASU, 2014, \textbf{11}, No.~1, 166--177.

\bibitem{GG22}
Gerasimenko~V.~I., Gapyak~I.~V., J. Stat. Phys., 2022, \textbf{189}, No.~2,
  \doi{10.1007/s10955-022-02958-8}.

\bibitem{GerRS}
Gerasimenko~V.~I., Ryabukha~T.~V., Stashenko~M.~O., J. Phys. A: Math. Gen.,
  2004, \textbf{37}, No.~42, 9861--9872, \doi{10.1088/0305-4470/37/42/002}.

\bibitem{Ban06}
Banasiak~J., Arlotti~L., Perturbations of Positive Semigroups with
  Applications, Springer, New York, 2006, \doi{10.1007/1-84628-153-9}.

\bibitem{GG2023PrIntM}
Gerasimenko~V.~I., Gapyak~I.~V., Proc. Inst. Math. NASU, 2023, \textbf{20},
  No.~1, 729--804, \doi{10.3842/trim.v20n1.528}.

\bibitem{BGSRS2023}
Bodineau~T., Gallagher~I., Saint-Raymond~L., Simonella~S., Ann. Math., 2023,
  \textbf{198}, No.~3, 921--1010, \doi{10.4007/annals.2023.198.3.3}.

\bibitem{BSR2016}
Bodineau~T., Gallagher~I., Saint-Raymond~L., Invent. Math., 2016, \textbf{203},
  No.~2, 493--553, \doi{10.1007/s00222-015-0593-9}.

\bibitem{Risken1996}
Risken~H., The Fokker-Planck Equation: Methods of Solution and Applications,
  Springer-Verlag, Heidelberg, 2nd edn., 1996,
  \doi{10.1007/978-3-642-61544-3_4}.

\end{thebibliography}

\ukrainianpart

\title{Кінетична еволюція відкритої системи пружних куль з початковими кореляціями}
\author{І. В. Гап'як}
\address{
 Національний університет «Львівська політехніка», Львів, 79013, вул. С. Бандери, 12
}

\makeukrtitle

\begin{abstract}
\tolerance=3000%
Обґрунтовано підхід до кінетичного опису еволюції виділеної пружної кулі в оточенні довільної, але скінченної кількості пружних куль з урахуванням початкових кореляцій в такій системі. На основі побудованих кінетичних кластерних розкладів виведено узагальнене кінетичне рівняння Фоккера–Планка з початковими кореляціями та побудовано послідовність явно визначених функціоналів від розв’язку цього рівняння.
\keywords кінетична теорія, рівняння Фоккера--Планка, нерівноважна статистична механіка, кластерний розклад, кореляції та флуктуації частинок, немарковські процеси

\end{abstract}

\end{document}